\documentclass[11pt]{article}

\usepackage[T1]{fontenc}
\usepackage[utf8]{inputenc}
\usepackage{lmodern}
\usepackage{amsmath,amssymb,amsthm,bm}
\usepackage{booktabs}
\usepackage{array}
\usepackage{enumitem}
\usepackage{geometry}
\usepackage{natbib}
\usepackage{hyperref}
\usepackage{microtype}
\usepackage{xcolor}
\usepackage{graphicx}

\hypersetup{colorlinks=true,linkcolor=blue,citecolor=blue,urlcolor=blue}
\newtheorem{proposition}{Proposition}
\newtheorem{corollary}{Corollary}
\theoremstyle{remark}
\newtheorem{remark}{Remark}

\newcommand{\R}{\mathbb{R}}
\newcommand{\E}{\mathbb{E}}
\newcommand{\one}{\mathbf{1}}
\newcommand{\wh}{\widehat}

\title{\textbf{Implementing Portfolio Weights Across Time Scales:}\\
A Spectral Multiresolution Framework for Strategic and Tactical Sleeves}
\author{Iro Tasitsiomi}
\date{November 2026}

\begin{document}
\maketitle

\begin{abstract}
We develop a framework for implementing a desired portfolio path across temporal scales and strategic and tactical sleeves. Rather than decomposing the inputs to portfolio construction (returns, risks, or signals), the framework takes the target portfolio as given and applies a linear multiresolution decomposition to the position process itself, that is, to the portfolio weights. This decouples portfolio construction from implementation: any upstream method can supply the desired path, and the framework addresses only its downstream implementation. In the quadratic benchmark, the full-path implementation problem is solved exactly in the Fourier (spectral) domain. For a fully invested portfolio, a constant-preserving decomposition places the net budget in the slow component while finer detail components represent zero-budget reallocations. Quadratic trading costs impose the exact frequency penalty $4\sin^2(\omega/2)$, so optimal implementation of the desired holdings path acts as a low-pass filter. The zero-frequency mode carries the net budget and is held by the strategic sleeve; when the strategic and tactical sleeves differ in holding and adjustment costs, joint optimization determines both the implemented amplitude of each zero-budget temporal mode and its allocation across sleeves. Under an economically interpretable ordering of those costs, the model yields a closed-form crossover frequency quantifying where the dominant allocation changes from strategic at lower frequencies to tactical at higher frequencies, and a dyadic band structure maps that crossover back to the scale decomposition. A synthetic illustration shows the crossover and its mapping to scales. Because the decomposition is exact and linear, the same full-path representation also supports retrospective attribution of return, risk, and turnover across scales and sleeves. We also note the relation of the spectral benchmark to transient impact, nonlinear costs, portfolio constraints, and state-space feedback control.
\end{abstract}

\vspace{0.5em}

\noindent\textbf{Disclaimer:} This research was conducted by the author in her personal capacity, independently of her employment. The views and opinions expressed herein are solely those of the author and do not necessarily reflect those of her employer or its affiliates.

\section{Introduction}

Institutional portfolio decisions are naturally organized across horizons. A strategic asset allocation may be intended to persist for years, tactical views may be expressed over months or quarters, systematic signals may operate over still shorter horizons, and execution decisions occur at yet higher frequency. In practice, however, these layers are often designed separately. Strategic asset allocation (SAA) is specified as a long-run policy portfolio, tactical asset allocation (TAA) is defined as a deviation from that policy, and trading is treated as a downstream implementation problem. This separation is operationally convenient, but it leaves an important modeling question unresolved: how should a portfolio position that varies through time be divided between strategic and tactical implementation when the relevant horizons are not known in advance?

Three strands of the literature are relevant. The first makes the investment environment itself multiscale: wavelet and spectral methods show that returns, correlations, covariances, risk, and portfolio opportunities can differ materially across horizons \citep{KimIn2010,ConlonCotterGencay2018,BergerGencay2020,ScalzoEtAl2021,NayarDouady2024,Piccotti2026}, and more recent dynamic multiscale approaches combine wavelet-based risk geometry with portfolio evolution and turnover control \citep{Alkhudaydi2026,AlkhudaydiMDPF2026}. The second focuses on dynamic implementation, in which current holdings are inherited states and transaction costs prevent an investor from moving instantaneously to the target position that would be optimal absent frictions. \citet{LiNg2000} provide a foundational multiperiod mean-variance formulation; \citet{GarleanuPedersen2013} derive optimal dynamic trading with predictable returns and quadratic trading costs, where predictors with different mean-reversion speeds generate different optimal trading speeds and therefore an implicit horizon structure in the desired portfolio; and \citet{BoydEtAl2017} and \citet{Noguer2026} integrate expected returns, risk, transaction costs, holding costs, forecasts, and market impact in practical multiperiod and control-based formulations.

The third strand treats SAA and TAA explicitly. Strategic allocation is usually tied to long-run capital-market assumptions, liabilities, risk budgets, or governance objectives, while tactical allocation represents active deviations around that policy. \citet{AnAngCollinDufresne2015} study how frequently tactical allocation decisions should be revisited when returns are predictable. \citet{KolmRitter2015} formulate multiperiod portfolio selection in the presence of transaction costs, and \citet{KolmRitter2026} develop a dynamic SAA--TAA model with an evolving strategic reference, tactical return predictors, and quadratic trading costs. More recently, \citet{SeppOssaKastenholz2026} combine strategic risk budgeting with tactical alpha, tracking-error, and turnover controls.

Here multiscale analysis is applied to the portfolio weights themselves, after portfolio construction, rather than to the returns, risks, covariances, or signals that feed it. This decouples portfolio construction from implementation: the desired path may come from any upstream portfolio-construction process, and the multiresolution analysis addresses only its downstream implementation. The allocation of each temporal position mode between two sleeves is optimized using specified carrying and adjustment costs. Let $w_t\in\R^N$ denote the vector of portfolio weights. We write
\begin{equation}
    w_t = w_t^{S} + \sum_{j=1}^{J} d_t^{(j)},
    \label{eq:basic_decomposition}
\end{equation}
where $w_t^{S}$ is a slow component, $d_t^{(j)}$ are progressively finer-scale detail components, and $J$ is the number of detail scales. The decomposition defines temporal modes of the position path; it does not itself assign them to the strategic or tactical sleeve.

The framework proceeds in three steps. First, for a fully invested portfolio, a constant-preserving linear decomposition places the unit net budget in the slow component and makes each detail component a zero-budget reallocation, which separates the decomposition of net capital from that of temporal variation in holdings. Second, in the quadratic benchmark, trading costs impose an exact Fourier penalty of $4\sin^2(\omega/2)$ under periodic boundary conditions, so the optimal tracking rule is a low-pass filter of the desired holdings path. Third, we optimize the implementation of each zero-budget mode across strategic and tactical sleeves with different carrying and adjustment costs, with the zero-frequency (net-budget) mode pinned to the strategic sleeve. When the strategic sleeve is cheaper to carry but more costly to adjust, the model yields a closed-form crossover: low-frequency modes are strategic-dominant and high-frequency modes are tactical-dominant, with the crossover frequency determined by relative costs rather than imposed in advance.

\paragraph{Contribution and relation to existing results.}
The individual ingredients are classical, and well known. The low-pass implementation rule is a first-difference penalized least-squares smoother of the Whittaker type \citep{Whittaker1923}, with trading costs supplying the roughness penalty; the Hodrick--Prescott filter \citep{HodrickPrescott1997} is the second-difference member of the same family. The effective sleeve cost is the parallel sum of \citet{AndersonDuffin1969}, and the crossover is elementary algebra on that sum. The quadratic structure also underlies the dynamic-trading results of \citet{GarleanuPedersen2013}. Closest in spirit is the spectral decomposition of a portfolio's expected return across horizons by \citet{ChaudhuriLo2019}, which measures timing skill across horizons; here the decomposed object is the holdings path, and the purpose is its downstream implementation across strategic and tactical sleeves. To our knowledge, decomposing the holdings path for the purpose of allocating it across implementation sleeves is new. The contribution is therefore not a new filter or a new optimization theorem. It is the application of these tools to the downstream implementation of a desired holdings path: (i) a budget-preserving decomposition of the portfolio weights themselves, rather than of the returns, risks, or signals used to construct them, that separates net capital from temporal reallocation; (ii) the use of frequency-dependent trading costs on position modes to divide each mode jointly between two sleeves, rather than assigning sleeves ex ante; (iii) an economically interpretable cost ordering under which a unique closed-form strategic/tactical crossover exists, together with the conditions under which it does not; and (iv) an explicit statement of where the exact spectral benchmark stops holding. We make no claim about realized investment performance; a causal implementation evaluated on historical data is the subject of ongoing work (Section~\ref{sec:extensions}).

The rest of the paper is organized as follows. Section~\ref{sec:decomposition} establishes the decomposition and its budget properties. Section~\ref{sec:transactioncosts} characterizes implementation costs across frequencies. Section~\ref{sec:saa_taa} solves the strategic/tactical sleeve-allocation problem, derives the crossover, and links the frequency modes back to the scale decomposition. Section~\ref{sec:numerical} presents a numerical illustration. Section~\ref{sec:discussion} discusses implementation implications, alternative representations, attribution as a full-path use case, and limitations. Section~\ref{sec:extensions} outlines extensions. Appendix~\ref{app:proof_prop1} gives the matrix form of Proposition~\ref{prop:sleeve_allocation} and its proof, and Appendix~\ref{app:notation} summarizes the notation.

\section{A Multiresolution Decomposition of Portfolio Positions}
\label{sec:decomposition}

\subsection{Portfolio weights as a temporal signal}

Consider $N$ risky or investable assets observed over $T$ dates, and let $w_t\in\R^N$, $t=1,\ldots,T$, be the portfolio-weight vector after rebalancing at date $t$. Here and below, $\one_n$ denotes the $n$-vector of ones and $I_n$ the $n\times n$ identity matrix. Let $W\in\R^{T\times N}$ stack the weights by time, with row $t$ equal to $w_t^\top$. Assume for now that the portfolio is fully invested,
\begin{equation}
    W\one_N=\one_T.
    \label{eq:fully_invested}
\end{equation}
Levered and benchmark-relative formulations are discussed later.

Let $L\in\R^{T\times T}$ denote a low-pass or scaling operator and let $D_1,\ldots,D_J\in\R^{T\times T}$ denote fine-scale detail operators such that
\begin{equation}
    I_T=L+\sum_{j=1}^{J}D_j.
    \label{eq:mra_identity}
\end{equation}
This is the reconstruction condition: the position path must be recoverable as a slow component plus scale-specific detail components. It applies to any linear multiresolution decomposition, not only orthogonal wavelets. Writing $W^S=LW$ and $W^{(j)}=D_jW$, Equation~\eqref{eq:mra_identity} gives $W=W^S+\sum_{j=1}^{J}W^{(j)}$, which at each date is Equation~\eqref{eq:basic_decomposition}.

We require the decomposition to preserve constants: the low-pass operator has unit response to a constant signal, while each detail operator annihilates constants,
\begin{equation}
    L\one_T=\one_T,
    \qquad
    D_j\one_T=0
    \quad\text{for all }j.
    \label{eq:constant_preserving}
\end{equation}
Equivalently, the low-pass component has unit gain at zero frequency and the detail components have zero DC response, apart from possible finite-sample boundary effects.

The budget implication is immediate. If $W\one_N=\one_T$ and $(L,D_1,\ldots,D_J)$ satisfies Equation~\eqref{eq:constant_preserving}, then full investment and linearity give
\begin{equation}
    W^S\one_N=LW\one_N=L\one_T=\one_T,
    \qquad
    W^{(j)}\one_N=D_jW\one_N=D_j\one_T=0
    \quad\text{for every }j.
    \label{eq:budget_result}
\end{equation}
Thus the low-frequency component carries the unit net investment, while each detail component is a zero-budget reallocation. Even if the original portfolio is long-only, the detail components will generally contain positive and negative entries; these entries should be interpreted as overlays relative to the slow base rather than as stand-alone long-only portfolios.

At this stage, the superscript $S$ means \emph{slow}; it does not yet identify an institutional strategic sleeve. The decomposition supplies a temporal representation, not a strategic/tactical assignment. In a Fourier representation the modes have a global frequency interpretation; in a wavelet representation the detail components are localized in both time and scale. Section~\ref{sec:saa_taa} subsequently determines how each temporal mode is allocated across strategic and tactical implementation sleeves from their relative economics, and Section~\ref{sec:modes_to_scales} shows how the Fourier modes used there aggregate back into the scales defined here.

\subsection{Benchmark-relative and levered portfolios}

The zero-budget result extends naturally to benchmark-relative active weights. Let
\begin{equation}
    a_t=w_t-b_t,
\end{equation}
where $b_t$ is a benchmark satisfying $\one^\top b_t=1$. Then $\one^\top a_t=0$. A decomposition satisfying Equation~\eqref{eq:constant_preserving} produces zero-budget components of $a_t$ at all scales. This is useful when the strategic portfolio is externally specified and the control problem concerns only active overlays.

For levered portfolios, replace the unit-budget condition by $\one^\top w_t=\ell_t$, where $\ell_t$ is net exposure. Rapid variation in $\ell_t$ places net exposure in detail components, so the decomposition of cross-sectional allocation must be distinguished from the decomposition of aggregate leverage; Remark~\ref{rem:budget} describes the consequence for the sleeve allocation.

\section{Transaction Costs and Spectral Penalties}
\label{sec:transactioncosts}

This section uses Fourier diagonalization of the periodic first-difference operator to translate quadratic trading costs into horizon-dependent costs on the position modes used later in the strategic/tactical allocation problem.

\subsection{Quadratic benchmark and spectral penalty}
\label{sec:quadratic}

Define the trade vector $u_t=w_t-w_{t-1}$. Quadratic implementation costs are
\begin{equation}
    \mathcal{C}_{\mathrm{quad}}=\sum_{t=1}^{T}u_t^\top R u_t,
    \qquad R\succeq0,
    \label{eq:quad_tc}
\end{equation}
where $R$ may be diagonal or encode cross-asset quadratic implementation costs. Such costs arise, for example, from linear temporary price impact and are a standard analytical benchmark in dynamic portfolio models \citep{AlmgrenChriss2001,GarleanuPedersen2013}. The quadratic case is especially tractable because the unitary Fourier transform preserves $L^2$ norms.

Write $\wh w(\omega_k)=T^{-1/2}\sum_{t=1}^{T}w_te^{-i\omega_kt}$ for the unitary discrete Fourier transform (DFT) of the position path, where $\omega_k=2\pi k/T$, $k=0,\ldots,T-1$. We impose periodic boundary conditions solely for the exact finite-sample spectral calculation, identifying $w_0=w_T$. Under this convention a one-date shift multiplies the transform by $e^{-i\omega_k}$ (using $w_0=w_T$ and $e^{-i\omega_kT}=1$), so the first-difference operator is circulant and its Fourier multiplier is $1-e^{-i\omega_k}$ \citep{OppenheimSchafer1989,Gray2006}:
\begin{equation}
    \wh u(\omega_k)=(1-e^{-i\omega_k})\wh w(\omega_k).
    \label{eq:diff_fourier}
\end{equation}
Since $|1-e^{-i\omega_k}|^2=4\sin^2(\omega_k/2)$, the unitary Parseval identity gives
\begin{equation}
    \mathcal{C}_{\mathrm{quad}}=
    \sum_{k=0}^{T-1}4\sin^2(\omega_k/2)\,
    \wh w(\omega_k)^*R\wh w(\omega_k),
    \label{eq:spectral_cost}
\end{equation}
where $*$ denotes conjugate transpose. Thus quadratic adjustment costs impose the exact frequency penalty $4\sin^2(\omega/2)$, which behaves as $\omega^2$ near zero.

The separation extends to stationary transient impact \citep{Gatheral2010,GatheralSchiedSlynko2012}. If the impact between trades at dates $t$ and $v$ is a symmetric positive semidefinite quadratic form with a lag-dependent kernel $K_{t-v}$, the cost is again diagonal in frequency, with $R$ in \eqref{eq:spectral_cost} replaced by the matrix symbol $\wh K(\omega)=\sum_{\theta=0}^{T-1}K_\theta e^{-i\omega\theta}$; the instantaneous benchmark is $K_0=R$ and $K_\theta=0$ for $\theta\neq0$. Costs that are not quadratic in trades, such as proportional costs or square-root-per-unit impact (exponents $p=1$ and $p=3/2$ on $|u_{i,t}|$) \citep{Almgren2003,FarmerEtAl2013,BoydEtAl2017}, and liquidity that varies through time ($R_t$), couple the frequencies and call for numerical optimization (Section~\ref{sec:discussion}).

\subsection{Optimal implementation of a desired position path}

Let $w_t^\star$ be the frictionless position chosen by an upstream portfolio-construction model. For a scalar position, consider
\begin{equation}
    \min_{\{w_t\}}
    q\sum_{t=1}^{T}(w_t-w_t^\star)^2
    +r\sum_{t=1}^{T}(w_t-w_{t-1})^2,
    \qquad q>0,\quad r\ge0.
    \label{eq:quad_tracking}
\end{equation}
The tracking penalty can be interpreted as a local quadratic approximation to the loss of investment utility from deviating from the desired position; $r$ controls the cost of adjustment \citep{GarleanuPedersen2013,BoydEtAl2017}. Writing $\Delta$ for the first-difference operator, the normal equations are $(qI+r\Delta^\top\Delta)w=qw^\star$. Under the periodic convention the Fourier basis diagonalizes $\Delta^\top\Delta$, and applying the multiplier in \eqref{eq:diff_fourier} gives the optimal transmission coefficient
\begin{equation}
    \wh w(\omega)=H(\omega)\wh w^\star(\omega),
    \qquad H(\omega)=\frac{q}{q+4r\sin^2(\omega/2)}.
    \label{eq:H}
\end{equation}
This is the standard low-pass response of first-difference penalized quadratic smoothing, a Whittaker-type smoother \citep{Whittaker1923} as noted in the Introduction: slower variation is transmitted more fully and faster variation is attenuated more strongly. Note that $H(0)=1$: the zero-frequency mode passes through unchanged, so for a fully invested target the smoothed path remains fully invested.

\section{Joint Strategic and Tactical Allocation Across Position Modes}
\label{sec:saa_taa}

\subsection{From a temporal basis to implementation sleeves}

The conventional distinction between a strategic policy portfolio and tactical deviations can be written as $w_t=w^{\mathrm{SAA}}+\delta_t^{\mathrm{TAA}}$, with $\one^\top\delta_t^{\mathrm{TAA}}=0$. The strategic reference and tactical overlay are generally designated before implementation. By contrast, our decomposition identifies temporal modes of the desired position path without preassigning the reallocation modes to implementation sleeves.

Write the desired path as $w_t^\star=\bar w^\star+\tilde w_t^\star$, where $\bar w^\star=T^{-1}\sum_{t=1}^T w_t^\star$ is the time average and $\tilde w_t^\star$ has zero time average. In Fourier terms $\bar w^\star=T^{-1/2}\widehat w^\star(0)$ is the zero-frequency (DC) mode. A constant sequence has no energy at nonzero frequencies, so full investment ($\one^\top w_t^\star=1$ for all $t$) gives
\begin{equation}
    \one^\top\widehat w^\star(0)=\sqrt T,
    \qquad
    \one^\top\widehat w^\star(\omega_k)=0\quad(k\neq0),
    \label{eq:mode_budgets}
\end{equation}
that is, $\one^\top\bar w^\star=1$, and every nonzero-frequency mode is a zero-budget reallocation, as in Section~\ref{sec:decomposition}. The two cases are treated differently.

\emph{Net-budget mode ($k=0$).} The zero-frequency mode is the time average of
the desired portfolio, and it carries the entire net budget:
$\one^\top\bar w^\star=1$. We do not optimize this mode. How much capital to
invest is a policy decision, not a trade-off between slow and fast variation.
The full-investment condition is also incompatible with the mode-by-mode
problem: the optimizer applies a gain below one to every mode, which would
shrink the budget below one. We therefore fix this mode. It is implemented exactly,
$\widehat w_0=\widehat w^\star_0$, and is held entirely by the strategic sleeve,
$s_0=\widehat w^\star_0$ and $\tau_0=0$. In time-domain terms, the strategic
sleeve carries the policy portfolio $\bar w^\star$. A holding charge on this
mode would be the same in every feasible implementation, so it cannot change
which implementation is best and is omitted.

\emph{Reallocation modes ($k\neq0$).} Every other mode is a pure reallocation:
it moves weight between assets but adds no net capital. Formally, by
\eqref{eq:mode_budgets}, each desired mode
$w^\star_\omega\equiv\widehat w^\star(\omega)$ with $\omega=\omega_k$, $k\neq0$,
lies in the zero-budget subspace $V=\{x\in\mathbb C^N:\one^\top x=0\}$. Here the
budget constraint is linear: scaling or adding zero-budget modes leaves them
zero-budget. These modes can therefore be optimized freely. For each of them,
let $s_\omega,\tau_\omega\in V$ be the portions implemented through the
strategic and tactical sleeves, so that the combined implemented mode is
\begin{equation}
    w_\omega=s_\omega+\tau_\omega.
\end{equation}

The implemented path is therefore fully invested at every date, the strategic sleeve has unit budget at every date, and the tactical sleeve is a zero-budget overlay at every date, consistent with $\one^\top\delta_t^{\mathrm{TAA}}=0$. The strategic sleeve is not constant: it is the policy portfolio plus whatever share of the slow reallocation modes the optimization assigns to it.

\begin{remark}[Net exposure in the tactical sleeve]
\label{rem:budget}
The pinned treatment of the zero-frequency mode relies on full investment and on a zero-budget tactical overlay. If the tactical sleeve may hold net exposure (a levered or cash-funded overlay), or if the budget varies over time as in Section~\ref{sec:decomposition}, the zero-frequency mode must instead be optimized subject to its own affine budget constraint, and rapidly varying leverage can place net exposure in nonzero-frequency modes outside $V$. The closed form below does not cover those cases.
\end{remark}

\subsection{Joint optimal sleeve allocation}

Each sleeve $m\in\{S,T\}$ has a quadratic \emph{holding or commitment} coefficient $\eta_m>0$ and an adjustment-cost coefficient $r_m\ge0$. The corresponding time-domain objective is
\begin{align}
\Phi_t(\tilde s_t,\tilde\tau_t)
={}&q\|\tilde s_t+\tilde\tau_t-\tilde w_t^\star\|^2
+\eta_S\|\tilde s_t\|^2+\eta_T\|\tilde\tau_t\|^2 \nonumber\\
&+r_S\|\tilde s_t-\tilde s_{t-1}\|^2
+r_T\|\tilde\tau_t-\tilde\tau_{t-1}\|^2,
\label{eq:time_domain_st_objective}
\end{align}
where tildes denote active (zero-time-mean, zero-budget) components, the strategic position is $s_t=\bar w^\star+\tilde s_t$, and the tactical position is $\tau_t=\tilde\tau_t$. Differences of the strategic position equal differences of $\tilde s_t$, so adjustment costs are unaffected by the pinned constant. The holding coefficients price the active exposure \emph{within} each sleeve, rather than tracking separately specified sleeve targets.

Summing \eqref{eq:time_domain_st_objective} over $t$ with periodic boundaries and applying Parseval's identity (Section~\ref{sec:quadratic}) turns the objective into a sum over nonzero frequencies. At frequency $\omega=\omega_k$, $k\neq0$, the cost coefficient of sleeve $m$ is
\begin{equation}
    c_m(\omega)
    = \eta_m+4r_m\sin^2(\omega/2),
    \qquad m\in\{S,T\},
    \label{eq:sleeve_costs_scalar}
\end{equation}
and the mode problem is to choose the strategic and tactical parts $s_\omega$ and $\tau_\omega$ to solve
\begin{equation}
    \min_{s_\omega,\tau_\omega}\;
    q_\omega\,|s_\omega+\tau_\omega-w_\omega^\star|^2
    +c_S(\omega)|s_\omega|^2
    +c_T(\omega)|\tau_\omega|^2,
    \label{eq:joint_sleeve_problem}
\end{equation}
with tracking coefficient $q_\omega=q$ for the objective above. We use the same scalar coefficients for every asset, so the problem separates across the coordinates of the mode in the zero-budget subspace $V$ and can be written for one scalar coordinate; asset-specific matrix costs are treated in Appendix~\ref{app:proof_prop1}.

The problem can be read as two nested questions. First, for a fixed combined mode $w_\omega=s_\omega+\tau_\omega$, the first-order conditions give $c_S(\omega)s_\omega=c_T(\omega)\tau_\omega$: cost-weighted exposure is equalized across the two sleeves. Solving this split gives a minimum aggregate sleeve cost of $c_{\mathrm{eff}}(\omega)|w_\omega|^2$, where $c_{\mathrm{eff}}$ is the parallel sum of the sleeve costs \citep{AndersonDuffin1969}. Second, the remaining problem balances the tracking loss against $c_{\mathrm{eff}}$ to decide how much of the desired mode to implement in total.

\begin{proposition}[Jointly optimal sleeve allocation]
\label{prop:sleeve_allocation}
For every nonzero frequency $\omega$, the unique solution to Equation~\eqref{eq:joint_sleeve_problem} is
\begin{align}
    w_\omega^{\mathrm{opt}}
    &=
    \frac{q_\omega}{q_\omega+c_{\mathrm{eff}}(\omega)}w_\omega^\star,
    \qquad
    c_{\mathrm{eff}}(\omega)
    =
    \frac{c_S(\omega)c_T(\omega)}{c_S(\omega)+c_T(\omega)},
    \label{eq:scalar_total_gain}\\
    \frac{s_\omega^{\mathrm{opt}}}{w_\omega^{\mathrm{opt}}}
    &=
    \frac{c_T(\omega)}{c_S(\omega)+c_T(\omega)},
    \qquad
    \frac{\tau_\omega^{\mathrm{opt}}}{w_\omega^{\mathrm{opt}}}
    =
    \frac{c_S(\omega)}{c_S(\omega)+c_T(\omega)}.
    \label{eq:scalar_sleeve_shares}
\end{align}
\end{proposition}

The tracking coefficient and the effective cost determine the total exposure implemented; relative sleeve costs determine its allocation, and the lower-cost sleeve receives the larger share. Unlike a preassigned policy-and-deviation split, both decisions follow from the same optimization. The proof, which also covers asset-specific matrix costs, is in Appendix~\ref{app:proof_prop1}. The closed form assumes that the sleeves can express the same mode and have additive quadratic costs, and it leaves the zero-frequency mode to the pinned treatment above; Section~\ref{sec:discussion} discusses the constraints that require a coupled optimization.

\subsection{An endogenous strategic/tactical crossover}

We consider a benchmark in which the strategic sleeve is cheaper to maintain but more costly to adjust than the tactical sleeve:
\begin{equation}
    \eta_S<\eta_T,
    \qquad
    r_S>r_T.
    \label{eq:benchmark_sleeve_ordering}
\end{equation}
This ordering is an economic specification, not an intrinsic property of the temporal decomposition. The $\eta_m$ terms are reduced-form exposure or commitment charges, not fixed fees or necessarily financing carry. For example, a strategic portfolio may face lower ongoing governance or active-risk charges but higher transition costs, while a tactical overlay may be easier to resize yet consume collateral or active-risk capacity. The ordering represents a possible institutional configuration, not a universal property of SAA and TAA; merely relabeling identical exposures would not create the tradeoff. Differences in adjustment costs alone would not yield an interior crossover: the lower-$r_m$ channel would be cheaper at all nonzero frequencies.

The shares in Equation~\eqref{eq:scalar_sleeve_shares} apply to nonzero frequencies and nonzero implemented modes. Their equality defines the crossover frequency by
\begin{equation}
    c_S(\omega_{ST})=c_T(\omega_{ST}).
    \label{eq:crossover_definition}
\end{equation}
For continuous allocation this is the equal-share point; if each mode must instead be assigned exclusively to one sleeve, it is the hard-assignment indifference point.

\begin{corollary}[Cost-based strategic/tactical crossover]
\label{cor:sleeve_crossover}
Under the benchmark ordering in Equation~\eqref{eq:benchmark_sleeve_ordering}, and for nonzero frequencies $\omega\in(0,\pi]$, if
\begin{equation}
    0<\eta_T-\eta_S<4(r_S-r_T),
    \label{eq:interior_crossover_condition}
\end{equation}
then there is a unique crossover frequency
\begin{equation}
    \omega_{ST}
    =
    2\arcsin\!\left(
        \sqrt{\frac{\eta_T-\eta_S}{4(r_S-r_T)}}
    \right)
    \in(0,\pi).
    \label{eq:sleeve_crossover}
\end{equation}
For $\omega<\omega_{ST}$, the strategic sleeve receives more than one-half of the implemented mode; for $\omega>\omega_{ST}$, the tactical sleeve receives more than one-half. A hard-assignment version selects the strategic sleeve below the crossover and the tactical sleeve above it.
\end{corollary}

\begin{proof}
Under the stated cost ordering, $c_S(\omega)-c_T(\omega)=(\eta_S-\eta_T)+4(r_S-r_T)\sin^2(\omega/2)$ is strictly increasing on $(0,\pi)$. Condition~\eqref{eq:interior_crossover_condition} gives opposite signs in the limit $\omega\to0^+$ and at $\omega=\pi$, hence a unique interior zero. Solving $c_S(\omega)=c_T(\omega)$ yields Equation~\eqref{eq:sleeve_crossover}, and Equation~\eqref{eq:scalar_sleeve_shares} establishes the relative sleeve shares.
\end{proof}

The low-frequency strategic and high-frequency tactical ordering is intuitive under the assumed sleeve economics: the strategic channel has lower holding costs, while the tactical channel has lower adjustment costs. The analytical result quantifies \emph{where} the dominant allocation changes. Expressed as a period, the equal-share threshold is $\Pi_{ST}=2\pi/\omega_{ST}$ sampling intervals: modes with periods longer than $\Pi_{ST}$ are strategic-dominant, while shorter-period modes are tactical-dominant. This is a threshold in relative sleeve shares, not a hard partition unless exclusive assignment is imposed. Because the zero-frequency mode is pinned to the strategic sleeve, the crossover describes how zero-budget temporal variation is divided between the sleeves; the net capital sits in the strategic sleeve irrespective of $\omega_{ST}$. For a real-valued path, modes at $\omega$ and $2\pi-\omega$ are complex conjugates with identical costs and shares, so it suffices to study $(0,\pi]$.

If $\eta_T-\eta_S\ge4(r_S-r_T)$, the strategic sleeve remains weakly cheaper throughout $(0,\pi]$, so no interior crossover exists; if $\eta_S\ge \eta_T$, strategic dominance at low frequencies is not implied. The crossover depends on relative sleeve costs, not on $q_\omega$ or the desired-mode amplitude: these latter quantities determine the total implemented exposure, while the sleeve-cost ratio determines its division. Thus, the split is \emph{endogenous conditional on the selected basis and the sleeve-cost specification}. With stationary transient impact, $4r_m\sin^2(\omega/2)$ is replaced by a frequency-dependent kernel cost, and with nonquadratic adjustment costs sleeve shares also depend on trade amplitude; in either case the crossover need not have the closed form above (Section~\ref{sec:discussion}).

\subsection{From frequency modes back to scales}
\label{sec:modes_to_scales}

Sections~\ref{sec:decomposition} and~\ref{sec:saa_taa} use two different views
of the same position path. Section~\ref{sec:decomposition} splits it into a
slow part and $J$ detail scales. Sections~\ref{sec:transactioncosts} and
\ref{sec:saa_taa} solve the problem one Fourier frequency at a time. This
subsection connects the two views: each scale is a group of neighboring
frequencies.

\paragraph{Construction.} Cut the frequency range $[0,\pi]$ into $J+1$
non-overlapping bands. The lowest band, which includes $\omega=0$, defines the
slow component. Each remaining band defines one detail scale $j=1,\ldots,J$.
To build the operators, keep only the Fourier modes that fall in a band and
discard all others. Concretely, let
$\tilde\omega_k=\min(\omega_k,2\pi-\omega_k)$ be the frequency of mode $k$
folded into $[0,\pi]$, and let $\chi_0,\chi_1,\ldots,\chi_J$ be the indicator
functions of the bands. Define $L$ and $D_j$ as the operators that multiply
mode $k$ by $\chi_0(\tilde\omega_k)$ and $\chi_j(\tilde\omega_k)$,
respectively. These operators have the two properties required in
Section~\ref{sec:decomposition}:
\begin{itemize}[leftmargin=1.5em,itemsep=0.1em]
    \item The slow part and the details add back up to the original path,
    because every frequency belongs to exactly one band
    (Equation~\eqref{eq:mra_identity}).
    \item Constants are preserved: a constant path is the zero-frequency mode,
    which lies in the slow band, so $L\one_T=\one_T$ and $D_j\one_T=0$
    (Equation~\eqref{eq:constant_preserving}).
\end{itemize}
A natural choice is dyadic. Detail scale $j$ contains the modes with periods in
$[2^j,2^{j+1})$ sampling intervals, and the slow band contains all periods of
at least $2^{J+1}$.

\paragraph{Consequences.} Because the bands do not overlap, each scale is
a separate set of Fourier modes. The costs in
Equations~\eqref{eq:spectral_cost} and~\eqref{eq:joint_sleeve_problem} add up
across frequencies, and the optimal implemented mode and its sleeve split are
found one mode at a time. Therefore the implemented path, its trading cost, and
its strategic/tactical split all add up across scales, with no interaction
terms. The strategic share of scale $j$ is a weighted average of the
single-mode shares in Equation~\eqref{eq:scalar_sleeve_shares} over the modes in
its band.

The crossover period $\Pi_{ST}$ then classifies the scales:
\begin{itemize}[leftmargin=1.5em,itemsep=0.1em]
    \item scales whose bands lie entirely at periods longer than $\Pi_{ST}$ are
    strategic-dominant;
    \item scales whose bands lie entirely at periods shorter than $\Pi_{ST}$ are
    tactical-dominant;
    \item the one scale $j^\star=\lfloor\log_2\Pi_{ST}\rfloor$ whose band
    contains $\Pi_{ST}$ is split between the two sleeves.
\end{itemize}

\paragraph{Caveats.} Sharp frequency bands are not localized in time: each
scale component is spread over the whole sample. Smoother filters or wavelets
localize better, but then neighboring scales overlap in frequency and the
additivity above holds only approximately, because trading costs are no longer
diagonal in the scale basis (Section~\ref{sec:discussion}). We therefore treat the frequency analysis as the exact
benchmark and the scale decomposition as its reporting layer, which lets us
attribute capital, risk, and turnover to different horizons.

\section{Numerical Illustration}
\label{sec:numerical}

This section illustrates the mechanism on a synthetic desired path. It is not an empirical test, and it says nothing about realized performance. 

\paragraph{Setup.} There are $N=3$ assets and $T=1008$ daily dates. The desired path is a policy mix $\bar w=(0.60,0.30,0.10)$ plus three sinusoidal zero-budget reallocations with periods of 252, 56, and 9 dates, plus white noise (standard deviation $0.01$ per asset) projected onto the zero-budget subspace, so that the path is fully invested at every date. The tracking coefficient is $q=0.20$. Sleeve costs follow the ordering in \eqref{eq:benchmark_sleeve_ordering}, with the same scalar coefficients for every asset on $V$: $\eta_S=0.02$, $\eta_T=0.10$, $r_S=1.00$, $r_T=0.05$. Condition \eqref{eq:interior_crossover_condition} holds ($0<0.08<3.8$), and \eqref{eq:sleeve_crossover} gives $\omega_{ST}=0.2912$, that is, a crossover period $\Pi_{ST}\approx21.6$ dates, roughly one trading month.

\begin{figure}[t]
\centering
\includegraphics[width=\textwidth]{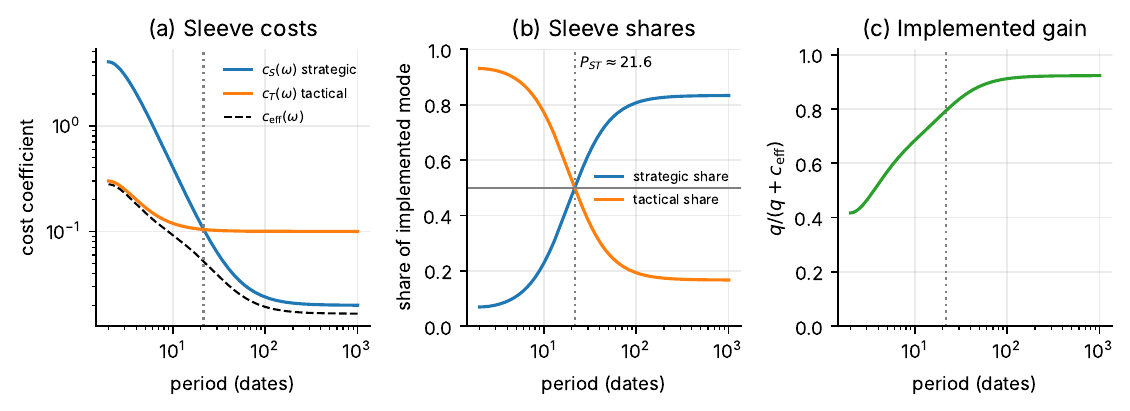}
\caption{Sleeve economics by period of the temporal mode. (a) Mode costs $c_S(\omega)$, $c_T(\omega)$ and the effective cost $c_{\mathrm{eff}}(\omega)$. (b) Strategic and tactical shares of the implemented mode; they are equal at the crossover period $\Pi_{ST}\approx21.6$ dates (dotted line). (c) Implemented gain $q/(q+c_{\mathrm{eff}}(\omega))$. Parameters as in the text.}
\label{fig:sleeves}
\end{figure}

\paragraph{Crossover.} Figure~\ref{fig:sleeves} plots the mode costs, sleeve shares, and implemented gain against the period of the mode. The strategic sleeve's share rises from about $0.07$ at a period of two dates to about $0.83$ at long periods, which is the limit $\eta_T/(\eta_S+\eta_T)$ as $\omega\to0$, and crosses one-half at $\Pi_{ST}$. The implemented gain $q/(q+c_{\mathrm{eff}})$ falls from about $0.92$ at long periods to about $0.42$ at a period of two dates: the fastest modes are the most heavily damped.

\begin{figure}[t]
\centering
\includegraphics[width=0.9\textwidth]{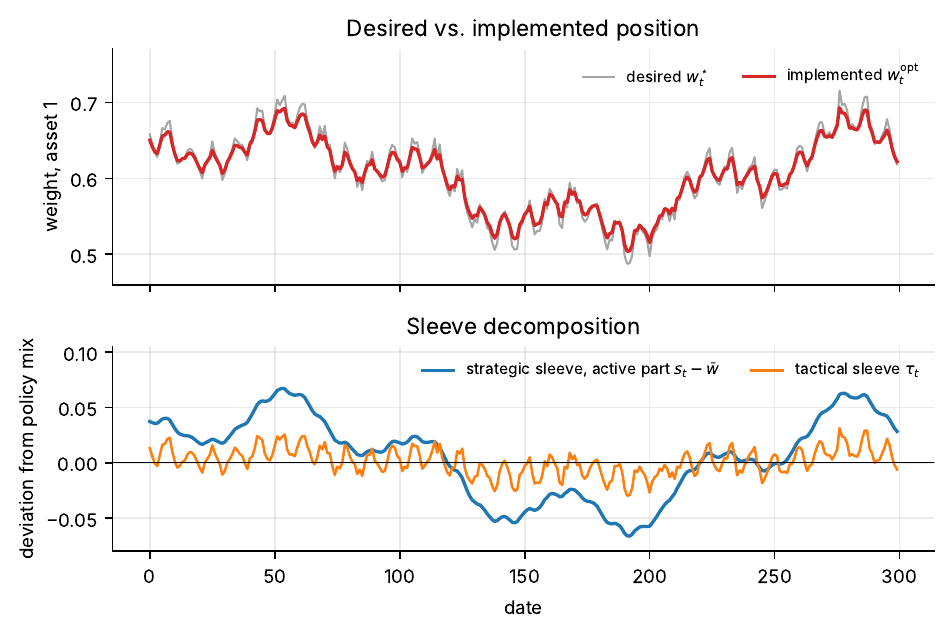}
\caption{Desired and implemented position for asset~1 (top), and the two sleeves (bottom). The strategic panel shows the active part $s_t-\bar w$, that is, the strategic sleeve net of the pinned policy weight; the tactical sleeve $\tau_t$ has zero time average by construction.}
\label{fig:paths}
\end{figure}

\paragraph{Paths.} Figure~\ref{fig:paths} shows the first asset over 300 dates. The implemented path follows the desired path and removes its fastest wiggles. The strategic sleeve, net of the constant policy weight, tracks the slow swings, and the tactical sleeve is a zero-mean overlay that carries the faster variation.

\paragraph{Scale attribution.} Table~\ref{tab:scales} applies the dyadic Fourier multiresolution analysis of Section~\ref{sec:modes_to_scales} with $J=6$ detail scales. The strategic share rises from $0.08$ at the finest scale to $0.83$ in the slow band and crosses one-half in scale $j=4$ (periods 16--32 dates), the band that contains $\Pi_{ST}$, as the analysis predicts. Scale $j=4$ contains little energy in this draw, so its share reflects the cost curves rather than the data. Overall, the mean squared trade per date falls from $723.8\times10^{-6}$ to $243.1\times10^{-6}$, a reduction of 66\%, while the implemented path retains 75\% of the variance of the desired active path; the Euclidean root-mean-square tracking error across assets is $0.012$. Turnover is cut most in the fastest scales (by about 80\% at $j=1$ and 55\% at $j=3$) and least in the slow band (about 15\%). Section~\ref{sec:attribution} discusses attribution of this kind more generally.

\begin{table}[t]
\centering
\small
\begin{tabular}{llrrrrr}
\toprule
 & & \multicolumn{2}{c}{Variance ($\times10^{4}$)} & Strategic & \multicolumn{2}{c}{Mean sq.\ trade ($\times10^{6}$)}\\
\cmidrule(lr){3-4}\cmidrule(lr){6-7}
Scale & Periods (dates) & Desired & Implemented & share & Desired & Implemented \\
\midrule
$j=1$ & 2--4 & 0.97 & 0.20 & 0.08 & 318.7 & 63.5 \\
$j=2$ & 4--8 & 0.45 & 0.16 & 0.12 & 55.6 & 18.4 \\
$j=3$ & 8--16 & 7.28 & 3.28 & 0.20 & 337.6 & 151.8 \\
$j=4$ & 16--32 & 0.15 & 0.09 & 0.52 & 1.2 & 0.8 \\
$j=5$ & 32--64 & 7.05 & 5.59 & 0.76 & 8.9 & 7.1 \\
$j=6$ & 64--128 & 0.02 & 0.02 & 0.79 & 0.0 & 0.0 \\
slow ($L$) & $\geq$128 & 28.25 & 23.98 & 0.83 & 1.8 & 1.5 \\
\midrule
Total (non-DC) & & 44.17 & 33.31 & & 723.8 & 243.1 \\
\bottomrule
\end{tabular}
\caption{Attribution by scale. Variance is the time variance of the active (zero-time-mean) path summed over assets. The strategic share is the average of $c_T/(c_S+c_T)$ over the modes in the band, weighted by the squared amplitude of the implemented mode. Mean squared trade is the average over dates of $\|w_t-w_{t-1}\|^2$ attributed to each band. The zero-frequency mode is pinned to the strategic sleeve and excluded.}
\label{tab:scales}
\end{table}

\section{Discussion}
\label{sec:discussion}

Separating the desired portfolio path from its implementation permits targets generated by different investment methods to be evaluated using the same implementation objective. In the stationary quadratic benchmark, spectral diagonalization also makes the cost of individual temporal modes explicit and simplifies optimization. More general representations may offer computational or conditioning advantages, but neither these advantages nor improvements in realized investment performance follow automatically from the framework.

The closed-form solution requires quadratic, time-invariant, separable costs and compatible temporal boundary conditions. Stationary transient impact is covered (Section~\ref{sec:quadratic}), but proportional or other nonquadratic adjustment costs make sleeve shares depend on trade amplitude as well as frequency, and the crossover then need not have the closed form of Corollary~\ref{cor:sleeve_crossover}. Time-varying liquidity and aggregate restrictions such as leverage, factor exposures, taxes, or tracking-error limits couple modes and sleeves, and common risk limits, cross-sleeve charges, or binding capacity constraints require a coupled optimization. Feasible implementations must enforce portfolio constraints on the \emph{combined} holdings, rather than optimize otherwise unconstrained components independently; joint numerical optimization may then be necessary. The numerical example of Section~\ref{sec:numerical} satisfies all of the stated conditions (scalar costs, a full-path noncausal solution, periodic boundaries, no constraints) and uses cost coefficients that are not calibrated to any market.

\subsection{Alternative temporal representations}

Fourier modes provide exact frequency separation for the stationary quadratic benchmark, including stationary transient impact (Section~\ref{sec:quadratic}), but do not localize variation in time. Wavelets offer time localization, potentially useful when target positions or liquidity vary across regimes, although trading-cost operators are not generally diagonal in a wavelet basis. State-space models take a different approach by specifying the evolution of positions and predictors; they allow feedback implementation but are not simply an alternative static transform. The appropriate representation therefore depends on the temporal structure of the targets, costs, and information available to the investor.

\subsection{Full-path and causal implementation}
\label{sec:lqr}

A desired position path can be specified in advance in applications such as calendar-based rebalancing to precommitted weights, announced index reconstitutions, portfolio transitions with prescribed intermediate allocations, strategic-allocation glide paths, and predetermined liability-hedging schedules. Such specifications do not necessarily determine future share quantities or trading volumes, which depend on realized prices and cash flows. Nor does knowledge of a terminal target or rebalance date by itself specify every intermediate target. Threshold-triggered rebalancing and targets derived from future investment signals generally cannot be known exactly in advance.

The spectral solution optimizes a specified full desired-position path. A real-time trading policy must instead use only information available at the decision date, including any forecasts of future targets. Causal alternatives include model-predictive control (MPC), which reoptimizes over a forecast horizon and executes only the first trade, and state-space feedback control. These implementations generally need not recover the exact full-path spectral solution or its strategic/tactical crossover. A causal implementation of the two-sleeve controller, and its evaluation on historical data, is deferred to ongoing work (Section~\ref{sec:extensions}). The full-path formulation nevertheless has a distinct and admissible use, retrospective attribution, taken up in Section~\ref{sec:attribution}. Appendix~\ref{app:causal_mpc} gives a finite-horizon MPC formulation, while Appendix~\ref{app:lqr} describes the corresponding linear-quadratic feedback setting.

\subsection{Attribution as a full-path use case}
\label{sec:attribution}

The full-path formulation has a second application that does not require a causal trading rule: attributing the realized outcomes of a holdings path across temporal scales and sleeves. Attribution is retrospective, so the complete realized holdings and return paths are available by construction, and a two-sided temporal decomposition is appropriate (it is not a trading rule, as Section~\ref{sec:lqr} explains). Let $y_{t+1}\in\R^N$ denote asset returns over the holding interval following date $t$, and let $w_t$ be the realized holdings. Given the position decomposition,
\[
w_t=w_t^S+\sum_{j=1}^{J}d_t^{(j)}=s_t+\tau_t,
\]
the realized portfolio return admits the exact additive attribution
\begin{equation}
    w_t^\top y_{t+1}
    =(w_t^S)^\top y_{t+1}+\sum_{j=1}^{J}(d_t^{(j)})^\top y_{t+1}
    =s_t^\top y_{t+1}+\tau_t^\top y_{t+1}.
    \label{eq:return_attribution}
\end{equation}
The first equality holds for any linear decomposition satisfying \eqref{eq:mra_identity}, and the second for any sleeve split with $s_t+\tau_t=w_t$. Because the detail components are zero-budget by \eqref{eq:budget_result}, the net budget, and with it any cash or risk-free return earned on that budget, attaches entirely to the slow component; the contributions of the detail components are the same whether returns are measured in total or in excess of cash. The realized path can therefore be used to identify which temporal horizons and which sleeves contributed to gross return. The same representation supports attribution of exposure, turnover, tracking deviations, and implementation drag, and so helps to separate value generated by persistent positions from costs associated with faster variation.

\paragraph{Linear and quadratic quantities.} Additivity is automatic for linear quantities such as mean return, and \eqref{eq:return_attribution} holds date by date. Quadratic quantities need more care. Index the components by $c\in\{S,1,\ldots,J\}$ with positions $z_t^{(c)}$, component returns $\psi_{t+1}^{(c)}=(z_t^{(c)})^\top y_{t+1}$, and portfolio return $\psi_{t+1}=\sum_c\psi_{t+1}^{(c)}$. Stand-alone component variances do not add to the portfolio variance, because
\[
\operatorname{Var}(\psi)=\sum_c\operatorname{Var}(\psi^{(c)})+2\sum_{c<c'}\operatorname{Cov}(\psi^{(c)},\psi^{(c')}).
\]
An additive risk attribution instead assigns each component its covariance with the portfolio,
\begin{equation}
    \mathrm{VC}_c=\operatorname{Cov}\!\big(\psi^{(c)},\psi\big),
    \qquad
    \sum_c\mathrm{VC}_c=\operatorname{Var}(\psi),
    \label{eq:variance_attribution}
\end{equation}
which allocates the cross-component covariance terms automatically. The contributions $\mathrm{VC}_c$ can be negative, and a negative value means that the component diversifies the rest of the path. Tracking loss and trading cost have the same structure. With trades $u_t^{(c)}=z_t^{(c)}-z_{t-1}^{(c)}$, the quadratic cost \eqref{eq:quad_tc} becomes
\[
\mathcal C_{\mathrm{quad}}=\sum_{c,c'}\sum_{t=1}^T u_t^{(c)\top}Ru_t^{(c')},
\]
so stand-alone component costs add to the total only if the cross terms vanish. In the stationary quadratic Fourier benchmark they do. When $R$ (or the transient-impact kernel of Section~\ref{sec:quadratic}) is time invariant and the scales are the disjoint frequency bands of Section~\ref{sec:modes_to_scales}, the cost operator is diagonal in frequency, the cross terms vanish by Parseval's identity, and implementation cost is attributed exactly across scales, as in Table~\ref{tab:scales}. The sleeve costs in \eqref{eq:joint_sleeve_problem} are additive across sleeves by construction, whereas the tracking loss depends on the combined position $s_t+\tau_t$ and therefore carries a sleeve interaction term. Under nonquadratic costs, time-varying liquidity, or binding constraints, attribution remains possible, but the interaction effects must be allocated by an explicit rule.

\paragraph{The full-path solution as an oracle benchmark.} Under the same realized target path, initial holdings, feasible set, and objective, the ex post full-horizon optimum is a lower bound on the cost attained by any feasible causal implementation. The gap between a causal policy and this bound reflects forecast error, finite-horizon planning, and the choice of control rule. In the quadratic benchmark the gap can be attributed by temporal mode or scale in the same way as cost itself. Strictly, the bound applies to the finite problem with inherited initial holdings and no wraparound, which the periodic Fourier solution approximates away from the endpoints; a nonperiodic basis such as the discrete cosine transform, or a direct solution of the finite quadratic program, avoids this approximation. Used this way, the full-path framework is a benchmark against which causal rules are measured, not a rule that can be traded.

\paragraph{Interpretation and limits.} Two cautions apply. First, the scale components are an accounting device, not tradeable positions. Detail components are zero-budget overlays with long and short entries, and because a two-sided decomposition uses future holdings, it describes the realized path rather than the policy that generated it, and it does not show that the same split could be traded in real time. Second, the attribution depends on the chosen temporal basis and boundary treatment (periodic extension, symmetric extension, or tapering), and the strategic and tactical labels are model-based unless the sleeves correspond to observable instruments, mandates, or governance processes. Attribution therefore explains where realized return, risk, turnover, and implementation cost arose across horizons and sleeves; it does not by itself establish that any architecture improves realized performance.

\section{Extensions}
\label{sec:extensions}

Several extensions are natural.

\paragraph{Causal implementation and empirical evaluation.}
The numerical illustration uses a synthetic, full-path (noncausal) solution. We are developing a causal implementation of the two-sleeve controller, based on a one-period or receding-horizon rule that uses only information available at the decision date. We are also evaluating it on historical data, with a spread-and-impact cost model and out-of-sample timing.

\paragraph{Cross-scale risk budgets.}
Institutions could impose risk budgets not only by asset class or factor but also by temporal mode. A mandate might constrain fast tactical risk while allowing larger slow deviations, or cap the fraction of total turnover generated by the highest-frequency bands.

\paragraph{Liquidity-dependent horizon allocation.}
A natural extension is to estimate time-varying cost matrices $R_t$ and adapt horizon allocation to changing liquidity. Comparing wavelet, state-space, and receding-horizon formulations would then reveal whether localizing implementation costs materially changes holdings and trading expenses.

\paragraph{Recursive strategic drift.}
The strategic component need not be constant. Long-run capital-market assumptions, liabilities, demographics, or regime probabilities can make $w_t^S$ evolve slowly. A hierarchical controller could treat the strategic component as a slow state and tactical components as faster states, with information flowing between layers.

\paragraph{Intraday and high-frequency implementation.}
The logic of decomposing a desired holdings path by temporal scale carries over to positions with substantial intraday variation, where spread crossing and impact matter more. A high-frequency application, however, would require a microstructure-level execution model (order-book depth, queue position, fill probabilities, latency, inventory, transient impact) rather than a daily execution-cost approximation, and the present framework does not by itself establish the performance of any high-frequency implementation.

\appendix

\section{Additional Derivations}

\subsection{Matrix form of Proposition~\ref{prop:sleeve_allocation} and proof}
\label{app:proof_prop1}

Fix $\omega\neq0$ and suppress the subscript $\omega$. Let $V=\{x\in\mathbb C^N:\one^\top x=0\}$ be the zero-budget subspace, and let $Q$, $C_S$, and $C_T$ be Hermitian positive definite operators on $V$ (all inverses below are taken on $V$): $Q$ penalizes deviation from the desired mode $w^\star\in V$, and $C_S$ and $C_T$ are the quadratic strategic- and tactical-sleeve cost matrices, which may reflect holding, risk, governance, capital, and adjustment costs. With the matrix parallel sum $C_{\mathrm{eff}}=(C_S^{-1}+C_T^{-1})^{-1}$ \citep{AndersonDuffin1969}, the problem
\[
\min_{s,\tau\in V}F(s,\tau),\qquad
F(s,\tau)=(s+\tau-w^\star)^*Q(s+\tau-w^\star)+s^*C_Ss+\tau^*C_T\tau,
\]
has the unique solution
\begin{align}
    w^{\mathrm{opt}}&=(Q+C_{\mathrm{eff}})^{-1}Qw^\star,
    \label{eq:optimal_total_mode}\\
    s^{\mathrm{opt}}&=C_S^{-1}C_{\mathrm{eff}}w^{\mathrm{opt}},
    \label{eq:optimal_strategic_mode}\\
    \tau^{\mathrm{opt}}&=C_T^{-1}C_{\mathrm{eff}}w^{\mathrm{opt}}.
    \label{eq:optimal_tactical_mode}
\end{align}
Proposition~\ref{prop:sleeve_allocation} is the case $Q=q_\omega I$ and $C_m=c_m(\omega)I$ on $V$.

\emph{Proof.} The quadratic part of $F$ is bounded below by $s^*C_Ss+\tau^*C_T\tau$, which is positive definite in $(s,\tau)$, so $F$ is strictly convex on $V\times V$ and has at most one minimizer, which is characterized by its first-order conditions. Minimization can be done in two stages.

\emph{Inner problem.} For a fixed combined mode $w=s+\tau$, minimize $s^*C_Ss+\tau^*C_T\tau$ subject to $s+\tau=w$. Stationarity of the Lagrangian gives $C_Ss=C_T\tau=\lambda$ for a multiplier $\lambda\in V$. Substituting $s=C_S^{-1}\lambda$ and $\tau=C_T^{-1}\lambda$ into the constraint gives $w=(C_S^{-1}+C_T^{-1})\lambda$, hence
\[
\lambda=C_{\mathrm{eff}}w,\qquad s=C_S^{-1}C_{\mathrm{eff}}w,\qquad \tau=C_T^{-1}C_{\mathrm{eff}}w.
\]
The shares add up, since $(C_S^{-1}+C_T^{-1})C_{\mathrm{eff}}=I$. The minimum value is $\lambda^*C_S^{-1}\lambda+\lambda^*C_T^{-1}\lambda=\lambda^*C_{\mathrm{eff}}^{-1}\lambda=w^*C_{\mathrm{eff}}w$. The constraint is linear and the objective strictly convex, so this stationary point is the unique minimizer.

\emph{Outer problem.} Substituting the inner value, it remains to minimize over $w\in V$
\[
G(w)=(w-w^\star)^*Q(w-w^\star)+w^*C_{\mathrm{eff}}w .
\]
Because $Q+C_{\mathrm{eff}}\succ0$, $G$ is strictly convex. Setting its gradient to zero gives $Q(w-w^\star)+C_{\mathrm{eff}}w=0$, which is \eqref{eq:optimal_total_mode}. Substituting $w^{\mathrm{opt}}$ into the inner solution gives \eqref{eq:optimal_strategic_mode} and \eqref{eq:optimal_tactical_mode}. Since $w^\star\in V$ and every operator maps $V$ to $V$, the solution lies in $V$, and uniqueness follows from strict convexity. In the scalar case, $C_{\mathrm{eff}}=c_Sc_T/(c_S+c_T)$ and $C_S^{-1}C_{\mathrm{eff}}=c_T/(c_S+c_T)$, which gives \eqref{eq:scalar_total_gain} and \eqref{eq:scalar_sleeve_shares}. \hfill$\blacksquare$

\subsection{Causal implementation via model-predictive control}
\label{app:causal_mpc}

Let $\mathcal F_t$ denote information available at the date-$t$ trading decision. Admissible strategic and tactical trades must satisfy
\begin{equation}
    u_t^S=s_t-s_{t-1}\in L^0(\mathcal F_t),
    \qquad
    u_t^T=\tau_t-\tau_{t-1}\in L^0(\mathcal F_t),
    \label{eq:causal_adaptedness}
\end{equation}
where $L^0(\mathcal F_t)$ denotes the set of $\mathcal F_t$-measurable random variables (or vectors). Future desired positions can enter the date-$t$ decision only if they are already known or replaced by forecasts based on $\mathcal F_t$.

One causal implementation of the quadratic sleeve objective in Equation~\eqref{eq:time_domain_st_objective} is model-predictive control (MPC) \citep{GarciaPrettMorari1989}. At date $t$, construct an $\mathcal H$-period target forecast
\begin{equation}
    \widehat w_{t+h\mid t}^{\star}
    =\E\!\left[w_{t+h}^{\star}\mid\mathcal F_t\right],
    \qquad h=0,\ldots,\mathcal{H}-1.
    \label{eq:causal_forecasts}
\end{equation}
Conditional on the inherited sleeve positions $(s_{t-1},\tau_{t-1})$, choose planned positions $s_{t+h\mid t}$ and $\tau_{t+h\mid t}$ to solve
\begin{align}
    \min_{\{s_{t+h\mid t},\tau_{t+h\mid t}\}_{h=0}^{\mathcal{H}-1}}
    \sum_{h=0}^{\mathcal{H}-1}\Bigl[\,&
      q\|s_{t+h\mid t}+\tau_{t+h\mid t}
          -\widehat w_{t+h\mid t}^{\star}\|^2
      +\eta_S\|s_{t+h\mid t}\|^2
      +\eta_T\|\tau_{t+h\mid t}\|^2 \nonumber\\
      &+r_S\|\Delta s_{t+h\mid t}\|^2
      +r_T\|\Delta\tau_{t+h\mid t}\|^2\Bigr],
    \label{eq:causal_mpc_problem}
\end{align}
where the first planned changes are defined relative to actual inherited positions, $\Delta s_{t\mid t}=s_{t\mid t}-s_{t-1}$ and $\Delta\tau_{t\mid t}=\tau_{t\mid t}-\tau_{t-1}$; subsequent changes are differences between successive planned positions. Only the first planned trades are executed, $u_t^S=s_{t\mid t}-s_{t-1}$ and $u_t^T=\tau_{t\mid t}-\tau_{t-1}$, and the forecasts and optimization are updated at the next decision date. As in \eqref{eq:time_domain_st_objective}, the planned positions and targets in \eqref{eq:causal_mpc_problem} refer to active (zero-budget) components relative to the strategic policy portfolio; in real-time use that base is the policy portfolio currently in force, an input rather than an ex post time average. Portfolio constraints and terminal conditions may be included, but the resulting policy generally differs from the stationary, full-path Fourier solution.

For a fixed quadratic tracking loss, conditional-mean forecasts suffice: the conditional expected loss equals the loss against the conditional-mean target plus a conditional-variance term that does not depend on the planned position. This does not establish certainty equivalence for policies with future recourse, stochastic costs, or nonlinear objectives, and MPC need not preserve the exact spectral crossover of the full-path benchmark.

\subsection{Linear-quadratic control formulation}
\label{app:lqr}

The position-mode representation fits within standard linear-quadratic (LQ) control. At scale $j=1,\ldots,J$, stack the position overlay $d_t^{(j)}$ and scale-specific predictors $f_t^{(j)}$, with linear predictor dynamics $f_{t+1}^{(j)}=A_{f,j}f_t^{(j)}+\varepsilon_{t+1}^{(j)}$, into an augmented state, and take the trade $u_t^{(j)}=d_{t+1}^{(j)}-d_t^{(j)}$ as the control. With a discounted quadratic criterion in the state and the trade, the optimal policy is a linear feedback rule $u_t^{(j)}=-G_jx_t^{(j)}$ whose gain follows from the discounted algebraic Riccati equation \citep{AndersonMoore1990}. If the dynamics and cost matrices are block diagonal by scale, each scale solves an independent LQ problem; cross-scale dynamics, risk terms, or portfolio constraints require a joint solution, for which MPC is a natural numerical implementation \citep{GarciaPrettMorari1989}.

The link to \citet{GarleanuPedersen2013} runs through predictor persistence. If predictors decompose into modes $f_{t+1}^{(j)}=\rho_jf_t^{(j)}+\varepsilon_{t+1}^{(j)}$, slow predictors ($\rho_j$ near one) and fast predictors receive different effective trading speeds, because a short-lived forecast has less time to repay the cost of entering and exiting a position. The position-mode representation adds a layer on top of this: it resolves the implemented holdings into the temporal modes generated by those predictors and by the control law, which permits direct measurement of how much capital, risk, and turnover are associated with each horizon.

\section{Notation}
\label{app:notation}

The main notation is collected below. The subscript $S$ on cost parameters (strategic) and the superscript $S$ on $w_t^S$ (slow) are distinct.

\begin{center}
\small
\begin{tabular}{@{}p{0.27\textwidth}p{0.67\textwidth}@{}}
\toprule
Symbol & Meaning \\
\midrule
$w_t,\ w_t^\star,\ \bar w^\star$ & implemented and desired (frictionless) weights; time average of $w_t^\star$ (the zero-frequency mode) \\
$L,\ D_j,\ J$ & low-pass operator, detail operators, number of detail scales; superscript $S$ in $w_t^S$ means \emph{slow} \\
$\widehat w(\omega_k)$ & unitary DFT of the position path, $\omega_k=2\pi k/T$ \\
$s_\omega,\ \tau_\omega$ & strategic- and tactical-sleeve parts of a nonzero-frequency mode; subscripts $S,T$ on cost parameters denote the strategic and tactical sleeves \\
$q,\ q_\omega,\ Q_\omega$ & tracking coefficient (scalar) and tracking matrix (Appendix~\ref{app:proof_prop1}) \\
$\eta_m,\ r_m$ & holding (commitment) and adjustment-cost coefficients of sleeve $m\in\{S,T\}$ \\
$c_m(\omega),\ C_{m,\omega}$ & scalar and matrix mode costs of sleeve $m$; $C_{\mathrm{eff},\omega}$ is their parallel sum \\
$R,\ R_t,\ K_\theta$ & quadratic impact-cost matrices: instantaneous, time-varying, transient kernel at lag $\theta$ (Section~\ref{sec:quadratic}) \\
$\mathcal C_{\mathrm{quad}}$ & quadratic trading-cost functional \\
$H(\omega),\ \mathcal H$ & low-pass transmission coefficient; MPC planning horizon \\
$\omega_{ST},\ \Pi_{ST}$ & crossover frequency and crossover period \\
\bottomrule
\end{tabular}
\end{center}


\begin{thebibliography}{99}
\bibitem[Alkhudaydi(2026a)]{Alkhudaydi2026}
Alkhudaydi, M. H. (2026a).
Wavelet--PCA mirror-flow portfolios: Multiscale risk geometry and reduced-order dynamics on the simplex.
\emph{AIMS Mathematics}, 11(3), 6162--6216.
https://doi.org/10.3934/math.2026255.
\bibitem[Alkhudaydi(2026b)]{AlkhudaydiMDPF2026}
Alkhudaydi, M. H. (2026b).
A multiscale differential principal-feature architecture for portfolio optimization: Mathematical formulation and empirical results.
\emph{Networks and Heterogeneous Media}, 21(3), 1099--1145.
https://doi.org/10.3934/nhm.2026045.
\bibitem[Almgren and Chriss(2001)]{AlmgrenChriss2001}
Almgren, R. and Chriss, N. (2001).
Optimal Execution of Portfolio Transactions.
\emph{The Journal of Risk}, 3(2), 5--39.
https://doi.org/10.21314/JOR.2001.041.
\bibitem[Almgren(2003)]{Almgren2003}
Almgren, R. F. (2003).
Optimal execution with nonlinear impact functions and trading-enhanced risk.
\emph{Applied Mathematical Finance}, 10(1), 1--18.
https://doi.org/10.1080/135048602100056.
\bibitem[Anderson and Duffin(1969)]{AndersonDuffin1969}
Anderson, W. N., Jr. and Duffin, R. J. (1969).
Series and parallel addition of matrices.
\emph{Journal of Mathematical Analysis and Applications}, 26(3), 576--594.
https://doi.org/10.1016/0022-247X(69)90200-5.
\bibitem[Anderson and Moore(1990)]{AndersonMoore1990}
Anderson, B. D. O. and Moore, J. B. (1990).
\emph{Optimal Control: Linear Quadratic Methods}.
Englewood Cliffs, NJ: Prentice Hall.
\bibitem[An et al.(2015)]{AnAngCollinDufresne2015}
An, B.-J., Ang, A., and Collin-Dufresne, P. (2015).
How Often Should You Take Tactical Asset Allocation Decisions?
Columbia Business School Research Paper No. 15-27.
\bibitem[Berger and Gen\c{c}ay(2020)]{BergerGencay2020}
Berger, T. and Gen\c{c}ay, R. (2020).
Short-run wavelet-based covariance regimes for applied portfolio management.
\emph{Journal of Forecasting}, 39, 642--660.
https://doi.org/10.1002/for.2650.
\bibitem[Boyd et al.(2017)]{BoydEtAl2017}
Boyd, S., Busseti, E., Diamond, S., Kahn, R. N., Koh, K., Nystrup, P., and Speth, J. (2017).
Multi-Period Trading via Convex Optimization.
\emph{Foundations and Trends in Optimization}, 3(1), 1--76.
\bibitem[Chaudhuri and Lo(2019)]{ChaudhuriLo2019}
Chaudhuri, S. E. and Lo, A. W. (2019).
Dynamic Alpha: A Spectral Decomposition of Investment Performance Across Time Horizons.
\emph{Management Science}, 65(9), 4440--4450.
https://doi.org/10.1287/mnsc.2018.3102.
\bibitem[Conlon et al.(2018)]{ConlonCotterGencay2018}
Conlon, T., Cotter, J., and Gen\c{c}ay, R. (2018).
Long-run wavelet-based correlation for financial time series.
\emph{European Journal of Operational Research}, 271(2), 676--696.
https://doi.org/10.1016/j.ejor.2018.05.028.
\bibitem[Farmer et al.(2013)]{FarmerEtAl2013}
Farmer, J. D., Gerig, A., Lillo, F., and Waelbroeck, H. (2013).
How Efficiency Shapes Market Impact.
\emph{Quantitative Finance}, 13(11), 1743--1758.
https://doi.org/10.1080/14697688.2013.848464.
\bibitem[Garc\'{i}a et al.(1989)]{GarciaPrettMorari1989}
Garc\'{i}a, C. E., Prett, D. M., and Morari, M. (1989).
Model predictive control: Theory and practice---A survey.
\emph{Automatica}, 25(3), 335--348.
https://doi.org/10.1016/0005-1098(89)90002-2.
\bibitem[Gatheral(2010)]{Gatheral2010}
Gatheral, J. (2010).
No-Dynamic-Arbitrage and Market Impact.
\emph{Quantitative Finance}, 10(7), 749--759.
https://doi.org/10.1080/14697680903373692.
\bibitem[Gatheral et al.(2012)]{GatheralSchiedSlynko2012}
Gatheral, J., Schied, A., and Slynko, A. (2012).
Transient Linear Price Impact and Fredholm Integral Equations.
\emph{Mathematical Finance}, 22(3), 445--474.
https://doi.org/10.1111/j.1467-9965.2011.00478.x.
\bibitem[Gray(2006)]{Gray2006}
Gray, R. M. (2006).
Toeplitz and Circulant Matrices: A Review.
\emph{Foundations and Trends in Communications and Information Theory}, 2(3), 155--239.
https://doi.org/10.1561/0100000006.
\bibitem[G\^{a}rleanu and Pedersen(2013)]{GarleanuPedersen2013}
G\^{a}rleanu, N. and Pedersen, L. H. (2013).
Dynamic Trading with Predictable Returns and Transaction Costs.
\emph{The Journal of Finance}, 68(6), 2309--2340.
https://doi.org/10.1111/jofi.12080.
\bibitem[Hodrick and Prescott(1997)]{HodrickPrescott1997}
Hodrick, R. J. and Prescott, E. C. (1997).
Postwar U.S. Business Cycles: An Empirical Investigation.
\emph{Journal of Money, Credit and Banking}, 29(1), 1--16.
https://doi.org/10.2307/2953682.
\bibitem[Kim and In(2010)]{KimIn2010}
Kim, S. and In, F. (2010).
Portfolio allocation and the investment horizon: A multiscaling approach.
\emph{Quantitative Finance}, 10(4), 443--453.
https://doi.org/10.1080/14697680902960226.
\bibitem[Kolm and Ritter(2015)]{KolmRitter2015}
Kolm, P. N. and Ritter, G. (2015).
Multiperiod Portfolio Selection and Bayesian Dynamic Models.
\emph{Risk}, 28(3), 50--54.
\bibitem[Kolm and Ritter(2026)]{KolmRitter2026}
Kolm, P. N. and Ritter, G. (2026).
From Strategic Policy to Tactical Trades: Dynamic Asset Allocation with Predictable Returns and Trading Costs.
SSRN working paper, posted September 3, 2026; revised October 1, 2026.
https://ssrn.com/abstract=7384838.
\bibitem[Li and Ng(2000)]{LiNg2000}
Li, D. and Ng, W.-L. (2000).
Optimal Dynamic Portfolio Selection: Multiperiod Mean-Variance Formulation.
\emph{Mathematical Finance}, 10(3), 387--406.
https://doi.org/10.1111/1467-9965.00100.
\bibitem[Nayar and Douady(2024)]{NayarDouady2024}
Nayar, R. and Douady, R. (2024).
Multiscale Markowitz.
arXiv:2411.13792.
\bibitem[Noguer i Alonso(2026)]{Noguer2026}
Noguer i Alonso, M. (2026).
Anticipatory Portfolio Optimization.
arXiv:2606.04258.
https://doi.org/10.48550/arXiv.2606.04258.
\bibitem[Oppenheim and Schafer(1989)]{OppenheimSchafer1989}
Oppenheim, A. V. and Schafer, R. W. (1989).
\emph{Discrete-Time Signal Processing}.
Englewood Cliffs, NJ: Prentice Hall.
\bibitem[Piccotti(2026)]{Piccotti2026}
Piccotti, L. R. (2026).
Portfolio optimization with mean-variance-spectrum preferences.
\emph{The Quarterly Review of Economics and Finance}, 107, 102140.
https://doi.org/10.1016/j.qref.2026.102140.
\bibitem[Scalzo et al.(2021)]{ScalzoEtAl2021}
Scalzo, B., Arroyo, A., Stankovic, L., and Mandic, D. P. (2021).
Nonstationary Portfolios: Diversification in the Spectral Domain.
arXiv:2102.00477.
\bibitem[Sepp et al.(2026)]{SeppOssaKastenholz2026}
Sepp, A., Ossa, I., and Kastenholz, M. (2026).
Robust Optimization of Strategic and Tactical Asset Allocation for Multi-Asset Portfolios.
\emph{The Journal of Portfolio Management}, 52(4), 86--120.
https://doi.org/10.3905/jpm.2025.1.806.
\bibitem[Whittaker(1923)]{Whittaker1923}
Whittaker, E. T. (1923).
On a New Method of Graduation.
\emph{Proceedings of the Edinburgh Mathematical Society}, 41, 63--75.
https://doi.org/10.1017/S0013091500077853.

\end{thebibliography}
\end{document}